\documentclass[12pt,a4paper]{iopart}
\usepackage{amsmath,amssymb,bm,booktabs,microtype,graphicx}
\usepackage{url}
\usepackage[numbers,sort&compress]{natbib}
\usepackage{hyperref}
\usepackage{caption}

\graphicspath{{Ar/}{figures/}{SVG/}{Fig4/}{Fig5/}{Fig7/}}
\newcommand{\ii}{\mathrm i}
\newcommand{\dd}{\mathrm d}

\newcommand{\ig}[1]{\includegraphics[width={#1}]}
\renewcommand{\ig}[2]{\includegraphics[width={#1}]{#2}}
\newcommand{\bp}{\begin{minipage}}
\newcommand{\ep}{\end{minipage}}
\newcommand{\bt}{\begin{tabular}}
\newcommand{\et}{\end{tabular}}
\newcommand{\hs}{\hspace*}

\renewcommand{\bs}{\bigskip}
\renewcommand{\eref}[1] {(\ref{#1})}
\renewcommand{\Eref}[1] {Eq.~(\ref{#1})}
\renewcommand{\Fref}[1] {Fig.~\ref{#1}}
\newcommand{\be}{\begin{equation}}
\newcommand{\ee}{\end{equation}}
\newcommand{\ba}{\begin{eqnarray}}
\newcommand{\ea}{\end{eqnarray}}

\begin{document}

\title[Negative time delay  at atomic
  Cooper minima]
{Negative time delay and photoemission causality \\ at atomic Cooper minima}

\author{Anatoli S. Kheifets } 

\address{Research School of Physics, The Australian National University, Canberra ACT 2601, Australia}

\ead{a.kheifets@anu.edu.au }
\bs

\hs{1.5cm} \small \today

\begin{abstract}%\normalsize
Negative photoionization time delays frequently accompany atomic
Cooper minima (CM). Although various physical mechanisms give rise
to this phenomenon, its occurrence invites a general examination of
the constraints imposed by causality, since photoelectron emission
cannot precede photon absorption. Here we consider three distinct
mechanisms of negative time delay near Cooper minima: interference
between partial waves in noble-gas valence $np$ shells, many-electron
correlations at Amusia--Cooper minima in subvalence $ns$ shells of
the same atoms, and relativistic channel splitting in alkaline-earth
atoms. Within the local zero--pole framework of Ji et al. [New
J. Phys. {\bf 26}, 093014 (2024)], these three mechanisms admit a
common analytical interpretation. A generalized Fano
parameterization reproduces the calculated cross sections and, once
the phase branch is specified, the signs of the associated delay
excursions. Progressive inclusion of shake-up corrections in Ar $3s$
and Kr $4s$ drives the complex zeros across the real energy axis,
changing the local winding number and reversing the sign of the
corresponding time delays. In Mg, Ca and Sr, the imaginary parts of
the zeros in the two relativistic channels vary with the
fine-structure constant in the relativistic multichannel response
while their ratio remains close to the value of $-2$ dictated
by the spin--orbit eigenvalues. Within the local zero--pole
representation, retardedness constrains the pole but does not select
the zero half-plane. In all three cases, the negative delay
excursions are associated with the local minimum-phase branch.
Negative photoionization time delays are thus compatible with
causality.
\end{abstract}


\maketitle

%\end{document} %STOP!!

%\vspace*{-0.5cm}
%\footnotesize
%\tableofcontents
%\markboth{}{}
%\normalsize

\section{Introduction}
The possibility of negative time delay, or apparent advancement, in
quantum scattering was addressed by Wigner in his seminal causality
analysis \cite{Wigner1955}. By requiring that the scattered signal
respect the finite spatial extent of the interaction, Wigner derived a
lower bound on the energy derivative of an elastic scattering phase
shift. \citet{Smith1960} subsequently generalized the phase-delay
description to multichannel collisions through the lifetime matrix.
Together with Eisenbud's earlier doctoral thesis \cite{Eisenbud1948},
these developments gave rise to the Eisenbud--Wigner--Smith (EWS)
terminology, now widely accepted in scattering and attosecond
photoionization.

Unlike the elastic scattering phase considered by Wigner, the
photoionization phase is governed by both the outgoing continuum and
the photon--atom interaction
\cite{Schultze2010,Pazourek2015,Kheifets2023review}. Its energy
derivative need not represent the time spent by the electron in the
interaction region, and Wigner's finite-range bound does not directly
apply to it.

Recently, \citet{TahouriDahlstrom2026} revisited Wigner's causality
argument in the context of ultrafast photoionization. They considered
the correlation-induced Ar $3s$ Cooper minimum, termed the
Amusia--Cooper minimum (ACM) in recognition of the pioneering work of
\citet{Amusia1972}.  Their finite-pulse simulations demonstrated
causal photoelectron dynamics in both gauges despite opposite signs of
the stationary Wigner delays. Motivated by these findings, we examine
photoionization causality from a complementary perspective, based on
the analytic structure of the complex ionization amplitude following
\citet{Ji2024}.

Cooper minima are particularly suited to this analysis, as the
suppression of the dipole amplitude is often accompanied by rapid
phase variation and hence large time delays.  We consider three
physically distinct mechanisms that give rise to negative delays near
these minima.  (i) In noble-gas valence $np$ photoionization, radial
cancellation suppresses the normally dominant $np\to Ed$ dipole matrix
element while leaving the weaker $np\to Es$ partial-wave amplitude
finite; their coherent superposition determines the energy dependence
of the directional photoionization phase
\cite{KheifetsIvanov2010,Kheifets2013}. (ii) In subvalence $ns$
photoionization of the same class of atoms, intershell correlations
can induce or strongly modify a minimum, and the primary-hole
ionization amplitude depends on the modification of the interchannel
coupling by virtual shake-up (SU) configurations
\cite{LiMingxuan2025}. (iii) In
alkaline-earth $ns$ photoionization, the spin--orbit (SO) split
 continua can display oppositely signed phase excursions
near their respective minima \cite{Singor2025}. Similar cross-section
minima can thus conceal markedly different phase behavior and
microscopic dynamics.

We begin our quantitative analysis with Ar $3p$ photoionization.  The
coherent polarization-axis delay becomes far more negative than the
delays of either the $Es$ or $Ed$ channel, principally because the
\emph{sign-sensitive} relative dipole amplitude varies rapidly through
the minimum.  By contrast, the angle-integrated,
cross-section-weighted channel mean obeys an exact convexity bound.
We also fit the directional complex amplitude with a local causal
zero--pole representation. Its characteristic negative-delay scale is
controlled by a complex zero.

For the correlation-induced Ar $3s$ and Kr $4s$ minima we isolate
virtual SU corrections to the interchannel coupling. The Ar
calculation tests a restricted subset of the mechanism identified by
\citet{LiMingxuan2025}, and its extension to Kr predicts a similar
reversal of the positive delay near the ACM. Following \citet{Ji2024},
we parameterize the calculated cross sections and reconstruct the
associated delays and complex amplitudes. The comparison identifies a
change in the half-plane of the local complex zero upon inclusion of
SU correlations. By progressively scaling up the SU correction, we
trace the passage of the local zero across the real energy axis in
both atoms and the corresponding reversal of the sign of the time
delay.

We extend this analysis to the relativistically split minima of Mg, Ca
and Sr, using previously published results of \citet{Singor2025}. In
this case the two phase branches coexist in separate relativistic
channels. By varying the fine-structure constant in the relativistic
multichannel response, we drive the complex zeros towards the real
energy axis while maintaining the ratio of their imaginary parts close
to the SO eigenvalue ratio of $-2$. These  scans thus probe
changes in the correlated response at fixed atomic structure.  The
present work extends the zero--pole and winding-number framework of
\citet{Ji2024} by connecting the different phase branches to specific
microscopic atomic interactions.  These examples provide a common
analytical interpretation of distinct microscopic mechanisms without
requiring a universal lower bound on the photoionization delay.  We
treat the three classes in turn.

\section{Partial-wave interference at the Ar $3p$ Cooper minimum}
\label{sec:geometric}

\subsection{Directional interference and the limits of scattering-phase bounds}

For a fixed final ionic channel, we write the complex
photoionization amplitude as
\[
 D(\omega,\hat{\bm{k}})=|D(\omega,\hat{\bm{k}})|
 \exp[i\eta(E,\hat{\bm{k}})],
\]
where $\omega$ is the photon energy and $\hat{\bm{k}}$ is the
photoemission direction. The corresponding one-photon Wigner time
delay is
\be\label{eq:phase-delay}
\tau_W(\omega,\hat{\bm{k}})=\frac{\partial\eta}{\partial E}
=\operatorname{Im}\frac{\partial_\omega D}{D}.
\ee
The photoelectron energy is $E=\omega-I_p$ for a fixed channel
threshold $I_p$, so that the derivatives with respect to $E$ and
$\omega$ are identical.  Atomic units are used unless otherwise
stated.  Phase derivatives with respect to energy in atomic units are
converted to time using the atomic unit of time,
$24.2\times10^{-18}$~s.

For linearly polarized photoionization of Ar $3p$, the $3p\to Es$ and
$3p\to Ed$ amplitudes with $m=0$ interfere in the polarization
direction $\hat{\bm{k}}\parallel \hat z$.  The directional
photoionization amplitude along the polarization axis can then be
written
\be\label{eq:sd}
D_\parallel(\omega)=
A_s(\omega)e^{\ii\delta_s(E)}+
A_d(\omega)e^{\ii\delta_d(E)},
\ee
where $A_s$ and $A_d$ are real dipole coefficients including the
respective angular factors. The relative sign of these amplitudes is
essential for describing their coherent interference.
The continuum phases have a consistent Coulomb reference
and their threshold values are governed by the
Levinson--Seaton theorem \cite{PhysRevA.52.3824}.
Near the CM, these phases exhibit opposite
slopes, $\partial\delta_d/\partial E>0$ and
$\partial\delta_s/\partial E<0$.
However, a constraint on an individual scattering phase does not
automatically constrain the phase of the coherent ionization amplitude
\eref{eq:sd}. In particular, the interference depends on the relative
dipole amplitudes, including their signs, not only on the two
scattering phases.

\begin{figure}[htbp]
\hs{-5mm}
\centering
\ig{0.52\linewidth}{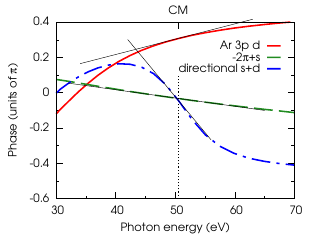}%{Ar/Fig1a.eps}
\hs{-5mm}
\centering
\ig{0.52\linewidth}{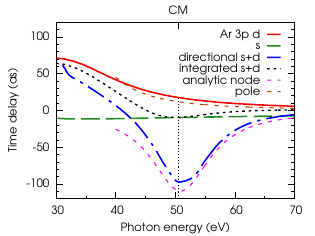}%{Ar/Fig1b.eps}

\caption{\small
Left: Ar $3p\to Ed$ and $3p\to Es$ scattering phases (red solid
and green dashed curves, respectively) and the phase of their
coherent $s+d$ combination along the polarization axis (blue dash-dotted
curve), all expressed in units of $\pi$. The tangents indicate the energy
derivatives of the associated  phases at the CM.
Right: The corresponding time delays are displayed using the
same colors and line styles as in the left panel. The
cross-section-weighted angle-integrated delay, defined by
\Eref{eq:weight}, is shown by the black dotted curve.
The magenta and orange dashed curves show the negative complex-node
and positive pole contributions, respectively, to the coherent
polarization-axis delay in the analytic Fano-like model given by
\Eref{eq:tauloc}.
\label{fig:arphases}}
\end{figure}

\Fref{fig:arphases} compares the individual scattering phases and
their coherent polarization-axis combination (left) with the
corresponding energy derivatives (right).  Near the CM, the $s$- and
$d$-channel phases vary much more moderately than the phase of their
coherent superposition. The pronounced negative slope of the polarization-axis phase is
therefore not evidence of an exceptionally large negative scattering
delay. It arises from the energy-dependent interference of the two
partial waves.

For an angle-integrated signal in which the orthogonal
partial waves are summed at the probability level, the interference
cross terms integrate to zero. Writing $\sigma_s,\sigma_d\ge0$ for the
corresponding integrated partial cross sections gives
\be\label{eq:weight}
\begin{aligned}
\bar\tau(\omega)&=\frac{\sigma_s\tau_s+\sigma_d\tau_d}{\sigma_s+\sigma_d},
\qquad \tau_\ell=\frac{d\delta_\ell}{dE},\\
\min\{\tau_s,\tau_d\}&\le \bar\tau\le \max\{\tau_s,\tau_d\}.
\end{aligned}
\ee
At the CM position, $\tau_d=+17.4$~as and
$\bar\tau=-9.6$~as, whereas the coherent directional
phase yields a delay of $-97.2$~as. The large directional
advancement is thus an angle-selective interference effect.
It gradually diminishes as the photoelectron emission direction
departs from the polarization axis \cite{PhysRevA.94.013423}.

\subsection{Negative delay in a strictly retarded local amplitude}

To test whether the observed negative directional delay is compatible
with causality, we construct a local analytic representation of the
complex polarization-axis amplitude. Under the usual growth
conditions, retardedness implies analyticity of the response in the
upper half of the complex energy plane
\cite{Nussenzveig1972,Toll1956}. This excludes poles but not zeros in
that half-plane. The Wigner time delay, being a spectral phase
derivative rather than the onset time of the response, can therefore
be negative without violating causality. A Fano-like representation
\cite{Ji2024} reads
\be\label{eq:localD}
 D_{\rm loc}(\omega)=C\frac{\omega-z}{\omega-p},\qquad
 z=E_z-\ii\gamma_z,\quad p=E_p-\ii\gamma_p,
\ee
with $\gamma_z,\gamma_p>0$ for the branch considered here.
The lower-half-plane pole is imposed as a retardedness constraint,
not inferred from the cross section. Fitting the complex Ar $3p$
photoionization amplitude over $45$--$65$~eV gives
\be\label{eq:zp}
 z=(50.9-6.0\ii)~\mathrm{eV},\qquad
 p=(32.8-6.4\ii)~\mathrm{eV}.
\ee

The retarded time-domain kernel corresponding to
Eq.~(\ref{eq:localD}), with
$D(\omega)=\int h(t)e^{\ii \omega t}\dd t$, is
\be\label{eq:h}
 h(t)=C\delta(t)-\ii C(p-z)\Theta(t)e^{-\ii pt} \ .
\ee
The lower-half-plane pole makes this response strictly retarded:
$h(t)=0$ for $t<0$. The location of the node does not affect this
retardedness condition, but it does determine the sign and magnitude
of the phase derivative. For the rational model of \Eref{eq:localD},
\be\label{eq:tauloc}
 \tau_{\rm loc}(\omega)=\operatorname{Im}\!\left[\frac1{\omega-z}-\frac1{\omega-p}\right]
 =-\frac{\gamma_z}{(\omega-E_z)^2+\gamma_z^2}
 +\frac{\gamma_p}{(\omega-E_p)^2+\gamma_p^2}.
\ee
The two terms are displayed separately in Fig.~\ref{fig:arphases}(right).
The lower-half-plane node produces the negative magenta contribution,
while the pole gives the positive orange contribution. Their sum
closely reproduces the blue RPAE directional delay near the CM.
Thus a response that is identically zero before excitation can
nevertheless exhibit a phase delay approaching $-100$~as: a negative
group delay does not imply emission before photon absorption.

Because the pole contribution is nonnegative, the negative node term
sets a lower limit for this particular rational model:
\be\label{eq:zerobound}
\tau_{\rm loc}(\omega)\ge -\frac{1}{\gamma_z}\simeq-109~\mathrm{as}.
\ee

\section{Correlation-induced ACM in noble-gas $ns$ subshells}
\label{sec:correlation}

\subsection{The primary hole and its SU transformation}

The correlation-induced ACM in the subvalence $ns$ shells of noble
gases, exemplified by Ar $3s$ and Kr $4s$ in the following, differs
from the partial-wave interference at $np$ minima of noble-gas valence
shells.  In  nonrelativistic $ns$ photoionization, the only
dipole-allowed channel is $ns\to Ep$. Consequently, the ACM is not
filled in by contributions from other partial waves.  The ACMs are
induced by intershell coupling with the corresponding valence $np$
shell, and the $ns$ photoionization amplitude is particularly
sensitive to virtual SU excitations in the latter shell
\cite{LiMingxuan2025} and to self-interaction corrections
\cite{Zhai2026}. The importance of the SU excitations was demonstrated
previously in studies of $3s$ autoionization in Ar \cite{AK81,AK82}
and its isoelectronic sequence \cite{vanKampen1997}.

\begin{figure}[htbp]
\hs{-5mm}
\centering
\ig{0.62\linewidth}{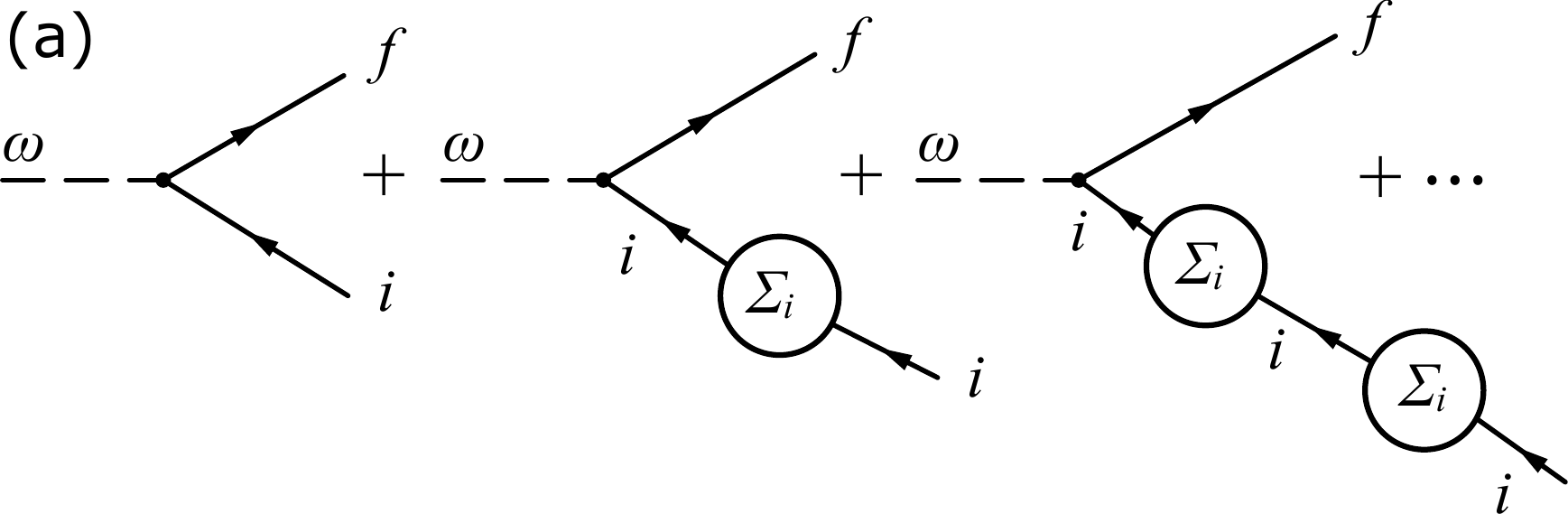}%{SVG/Fig2a.pdf}
\hs{2mm}
\centering
\ig{0.35\linewidth}{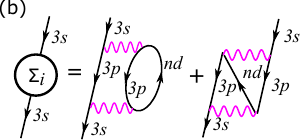}%{figures/Fig2b.pdf}

\caption{\small
Diagrammatic representation of the SU process in single-photon
ionization of Ar $3s$. (a) Photoionization amplitude with successive self-energy
insertions $\Sigma_i$ on the outgoing hole line, $i\equiv 3s^{-1}$;
(b) Direct and exchange contributions of the $3p^{-2}nd$ SU
configurations to the hole self-energy. Straight lines directed to the
right represent excited electrons, and those directed to the left
represent holes; wavy lines denote the Coulomb interaction, and the
dashed line denotes the absorbed photon. Adapted from
Refs.~\cite{AmusiaKheifets1984} and \cite{Kheifets2022}.
\label{fig:hole-diagrams}}
\end{figure}

A natural description of the SU excitations begins with the retarded
single-hole Green's function
\cite{AmusiaKheifets1984}. Figure~\ref{fig:hole-diagrams}(a)
illustrates its diagrammatic representation taking Ar as an
example: following photon absorption, the primary hole
$i\equiv 3s^{-1}$ undergoes repeated virtual transformations into SU
configurations, represented diagrammatically by the irreducible
self-energy insertion $\Sigma_i$ in the Green's function.  Summing
this series dresses the primary-hole propagator.  The self-energy
itself is expanded in \Fref{fig:hole-diagrams}(b), where the direct
and exchange Coulomb couplings connect the primary hole $3s^{-1}$ to
two-hole-one-particle $3p^{-2}nd$ configurations. The dominant
contribution comes from the $3p^{-2}3d$ term, while higher $nd$
excitations play a lesser role.  The corresponding retarded Green's
function is
\be\label{eq:G}
 G_i(z)=\big[z-\epsilon_i-\Sigma_i(z)\big]^{-1},
 \qquad \operatorname{Im}z>0.
\ee

\subsection{SU mediation of interchannel coupling}

A consistent treatment of SU excitations requires substantial
modification of the ionization amplitude that goes beyond the
diagrammatic series of \Fref{fig:hole-diagrams}. More complex diagrams,
obtained by inserting the photon absorption vertex into the electron
and hole lines of the self-energy diagrams, should also be taken into
account \cite{Kheifets1986}. Of this broader class of diagrams, some
can be incorporated into the effective intershell coupling, as shown
in Fig.~4 of \cite{AK81}. Others, such as those associated with
ground-state correlation \cite{AK85,K85a}, should be included
explicitly in the modified photon absorption vertex. Such a
comprehensive treatment is computationally demanding and has been
accomplished for several discrete autoionizing $3s^{-1}np$ states
in Ar \cite{AK81,Kheifets1986}.

\begin{figure}[htbp]
\centering
\ig{0.6\linewidth}{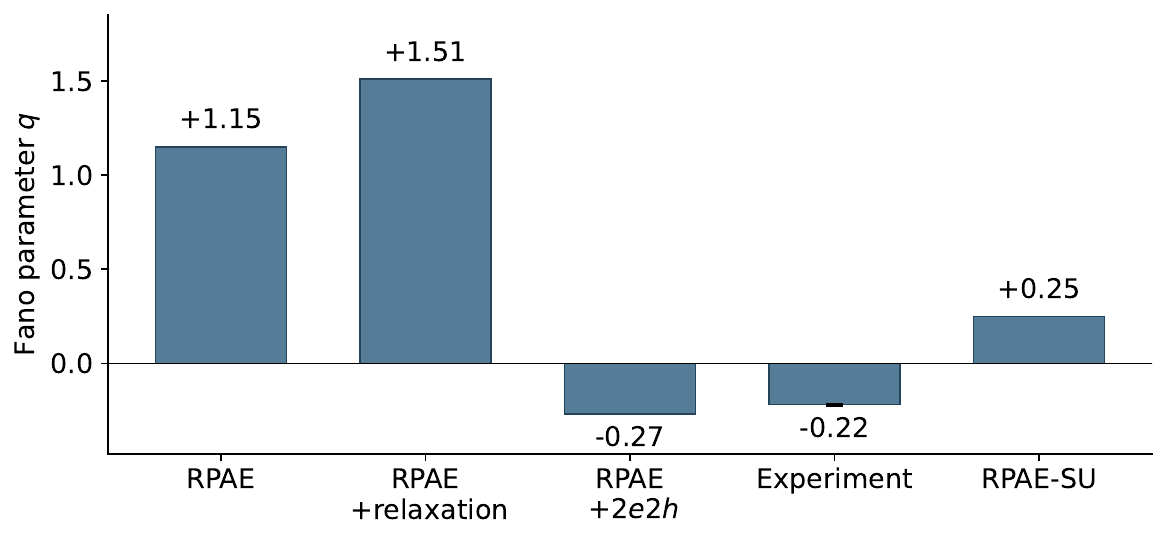}%{Tab1/Table1.pdf}
\caption{\small
The Fano asymmetry parameter $q$ of the Ar $3s^{-1}4p$
autoionizing resonance. The first four bars represent the
theoretical and experimental results reported in
Ref.~\cite{AK81}. The last bar shows the
present RPAE-SU result obtained in the length gauge,
with SU corrections restricted to the intershell coupling.
}
\label{fig:fano1981}
\end{figure}

In the present application, we restrict ourselves to the modification
of the intershell coupling. The rationale for this restriction is
threefold. First, \citet{LiMingxuan2025} considered a broad class of
SU corrections to Ar $3s$ photoionization near its ACM and identified
the modification of the interchannel coupling with the valence $3p$
shell as the dominant contribution to the reversal of the time delay.
Second, we compare the present restricted SU treatment of the Ar
$3s^{-1}4p$ autoionizing resonance with the more comprehensive
treatment of \cite{AK81}. The most striking effect of SU excitations
is the reversal of the sign of the Fano asymmetry parameter $q$, as
illustrated in \Fref{fig:fano1981}. Although the present restricted SU
treatment does not reverse the sign of $q$, it brings its value
significantly closer to experiment. Third, restricting the SU
correction to the intershell coupling allows us to introduce a scaling
parameter and to trace the migration of the complex zero of the
photoionization amplitude across the real energy axis
as the SU contribution is progressively switched on.

\normalsize

\begin{figure}[htbp]
\hs{-5mm}
\centering
\ig{0.99\linewidth}{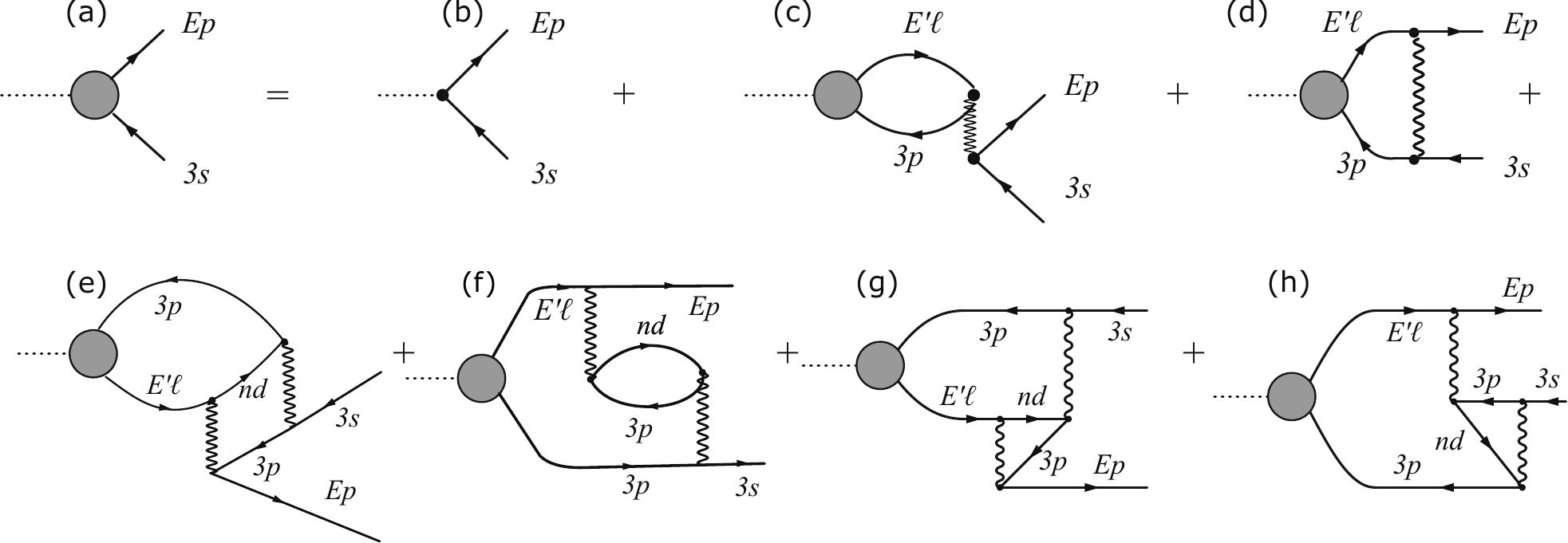}%{SVG/Fig33.pdf}
\caption{\small 
Diagrammatic representation of the Ar $3s$ photoionization amplitude:
  (a) correlated vertex, (b) bare dipole vertex, (c,d) direct and
  exchange RPAE contributions, and (e--h) additional virtual SU
  contributions beyond RPAE (RPAE-SU).  Expanded from
  \cite{PhysRevA.92.063422}.
  \label{fig:interchannel}}
\end{figure}

Since the pioneering work of \citet{Amusia1972}, the random phase
approximation with exchange (RPAE) has been an established theoretical
approach to describing the Ar $3s$ ACM. Within this approximation, the
$3s\to Ep$ channel is coupled to the $3p\to E\ell$ ($\ell=s,d$)
channels through the direct and exchange Coulomb interactions,
represented by diagrams (c) and (d) in
\Fref{fig:interchannel}. Diagram (a) represents the correlated
photoionization amplitude, while diagram (b) shows the bare dipole
vertex. Virtual SU excitations modify the interchannel coupling
through additional diagrams (e)--(h), involving intermediate
$3p^{-2}nd$ configurations. These corrections were considered in the
treatment of Ar $3s$ autoionization \cite{AK81} and in the subsequent
work on the Ar isoelectronic sequence \cite{vanKampen1997}.  They can
also be related to the corresponding SU diagrams of
\citet{LiMingxuan2025}.

By adopting the RPAE formalism of \cite{Kheifets2013},
we incorporate the SU corrections into the system of
integral equations for the reduced dipole matrix elements:
\ba
&&\langle E\ell\|D\|n_i\ell_i\rangle
=\langle E\ell\|r\|n_i\ell_i\rangle
\nonumber\\
&&+\frac{1}{3}\sum_{n_j\ell_j}
\mathop{\sum\!\!\!\int}_{E'\ell'}
\left[
\frac{
\langle E'\ell'\|D\|n_j\ell_j\rangle
\langle n_j\ell_j E\ell\|V+\Delta V_{\rm SU}
\|E'\ell'n_i\ell_i\rangle
}{
\omega-E'+\varepsilon_{n_j\ell_j}+i0
}
\right.
\nonumber\\
&&+\left.
\frac{
\langle n_j\ell_j\|D\|E'\ell'\rangle
\langle E'\ell'E\ell\|V\|n_j\ell_j n_i\ell_i\rangle
}{
\omega+E'-\varepsilon_{n_j\ell_j}
}
\right].
\label{eq:rpae-su}
\ea
Here $\omega$ is the photon energy and
$\varepsilon_{n_j\ell_j}$ is the orbital energy of the
occupied state $n_j\ell_j$. The combined summation and
integration extend over the discrete and continuum excited
states, respectively. The Coulomb matrix $V=2U-W$ contains
the direct ($U$) and exchange ($W$) contributions.
The SU correction $\Delta V_{\rm SU}$ modifies the
interchannel coupling in the time-forward term, while
the time-reverse term remains unchanged. The modified
Coulomb matrix is thus iterated to all orders in the
solution of the RPAE equations.

The correction $\Delta V_{\rm SU}$ is constructed from the two
classes of diagrams expressed analytically in Eqs.~(13) and (14)
of Ref.~\cite{AK81}. The discrete SU configurations
$3p^{-2}nd$ with $n=3,4,5$ are included for Ar, and the analogous
configurations $4p^{-2}nd$ with $n=4,\ldots,7$ are included for Kr.
The RPAE integral equations are solved for three channels in Ar:
$3s\to Ep$ and $3p\to E\ell$ ($\ell=0,2$). The corresponding
system of RPAE equations in Kr involves five channels, including
the additional $3d\to E\ell$ ($\ell=1,3$) channels.

\begin{figure}[htbp]
\hs{-5mm}
\ig{0.99\linewidth}{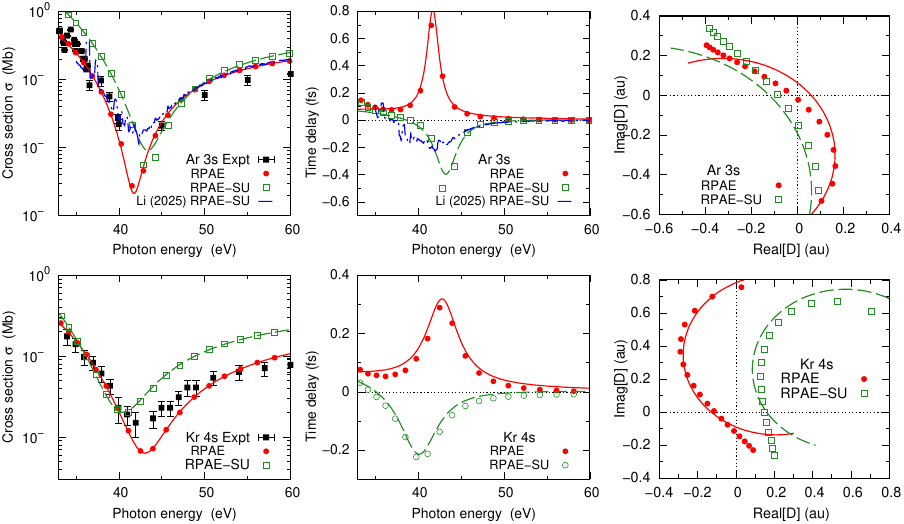}%{Fig5/Fig5.pdf}

% \hs{-5mm}
% \ig{0.35\linewidth}{Fig5/ARa.eps}
% \hs{-7mm}
% \ig{0.35\linewidth}{Fig5/ARb.eps}
% \hs{-7mm}
% \ig{0.35\linewidth}{Fig5/ARc.eps}

% \hs{-5mm}
% \ig{0.35\linewidth}{Fig5/KRa.eps}
% \hs{-7mm}
% \ig{0.35\linewidth}{Fig5/KRb.eps}
% \hs{-7mm}
% \ig{0.35\linewidth}{Fig5/KRc.eps}

\caption{\small Photoionization cross sections (left column), Wigner
  time delays (middle column), and trajectories of the complex dipole
  amplitudes (right column) for the Ar $3s$ (top row) and Kr $4s$
  (bottom row) subshells. The numerical RPAE and RPAE-SU results are
  shown by red filled circles and green open symbols, respectively.
  Solid red and dashed green lines show the corresponding Fano
  parameterization of the cross sections (\ref{eq:fano-cross}),
  reconstructed Wigner time delays (\ref{eq:fano-delay}), and complex
  dipole amplitudes (\ref{eq:pair}).  The RPAE-SU results of
  \citet{LiMingxuan2025}, digitized from their Fig.~2, are shown by
  blue lines in the upper left and middle panels. The experimental
  cross sections, shown by black squares with error bars, are from
  \citet{PhysRevA.47.3888} for Ar and \citet{0953-4075-27-8-010} for
  Kr.}
\label{fig:ArKr}
\end{figure}

Figure~\ref{fig:ArKr} demonstrates that the SU corrections to the
intershell coupling alone reverse the sign of the time delay in both
atoms. In Ar, the positive RPAE delay of nearly $700$~as is replaced
by a negative delay of roughly $-500$~as, with the ACM displaced
slightly toward higher photon energies. The cross section on the
high-energy side of the minimum is close to that calculated by
\citet{LiMingxuan2025}, although the minimum itself is deeper and the
negative delay is larger in magnitude.  In Kr, the positive delay of
about $300$~as is replaced by a negative delay of about $-230$~as,
with the ACM displaced toward lower photon energies. The calculated Kr
cross section overestimates the experimental values above the ACM.
The plain RPAE cross section is closer to experiment on the
high-energy side of the Kr minimum. The reversal occurs in both atoms
within the restricted SU model. The predicted negative time delay in
Kr near its ACM provides a particularly interesting subject for future
attosecond experiments.

\subsection{Fano parameterization and the winding-number ambiguity}

The sign reversal in \Fref{fig:ArKr} can be interpreted quantitatively
in terms of the complex zeros of the photoionization amplitude.
Following \citet{Ji2024}, we parameterize the cross section near the
ACM by a generalized Fano profile,
\be\label{eq:fano-cross}
 \sigma(\omega)=\sigma_0\left[
 \rho^2\frac{(\epsilon+q)^2}{1+\epsilon^2}+1-\rho^2\right]
 =\sigma_0\frac{(\epsilon+Q)^2+g^2}{1+\epsilon^2},
 \qquad \epsilon=\frac{\omega-E_p}{\gamma_p},
\ee
where $Q=\rho^2q$, $g^2=(1-\rho^2)(1+\rho^2q^2)$ and
$\gamma_p>0$. Here we use the photon energy $\omega$ as in
\Fref{fig:ArKr}; its derivative is identical to that with respect to
the photoelectron energy at a fixed channel threshold. We fit the five
parameters $\sigma_0,E_p,\gamma_p,Q,|g|$ independently to each of the
four calculated cross sections, minimizing the squared residuals of
$\ln\sigma$ over 32--60 eV for Ar and 30--60 eV for Kr.

The corresponding local complex amplitude and its Wigner time delay
are
\be\label{eq:pair}
 D_g(\omega)=C\frac{\epsilon+Q+\ii g}{\epsilon+\ii},
 \qquad |C|^2=\sigma_0/K,
\ee
\be\label{eq:fano-delay}
 \tau_g(\omega)=\frac{1}{\gamma_p}\left[
 \frac{1}{1+\epsilon^2}-\frac{g}{(\epsilon+Q)^2+g^2}\right].
\ee
The real normalization $K$ is determined from the numerical ratio
$\sigma/|D|^2$, which is approximately constant in the amplitude
convention used in \Fref{fig:ArKr}. The constant phase of $C$ is
chosen to align the analytical and numerical complex trajectories.
Neither constant affects the time delay. No energy-dependent phase
or time-delay data enter the cross-section fit. The sign of $g$,
which cannot be inferred from the cross section, is selected by
comparison with the microscopic phase behavior: $g<0$ for RPAE
and $g>0$ for RPAE-SU in both atoms.

The solid red and dashed green curves in the left column of
\Fref{fig:ArKr} show that the generalized Fano profile reproduces the
calculated cross sections very well. More importantly, the
reconstructed delays in the middle column reproduce the sharp positive
RPAE peaks and the negative RPAE-SU excursions near the ACM, without
fitting their magnitudes or widths independently. The complex
trajectories in the right column likewise reproduce the passage of the
numerical amplitudes on opposite sides of the origin, although
deviations remain away from the minimum.
Thus the local Fano representation provides a direct
link between the cross section, the phase derivative and the
change in the complex zero induced by SU correlations.

In the notation of \Eref{eq:localD}, the zero and pole of
\Eref{eq:pair} are
\be\label{eq:fano-zp}
 z=E_z-\ii\gamma_p g,\qquad E_z=E_p-\gamma_p Q,
 \qquad p=E_p-\ii\gamma_p.
\ee
Closing the real energy axis by a large upper-half-plane semicircle,
the Cauchy argument principle gives the winding number
\cite{Kheifets2025resonant}
\be\label{eq:winding-count}
 N=N_z-N_p,
\ee
where $N_z$ and $N_p$ are the numbers of zeros and poles enclosed
by the contour, counted with multiplicity. In the local zero--pole
representation, the pole remains in the lower half-plane and hence
$N_p=0$. The winding number is therefore determined entirely by
the zero count: $N=1$ for an upper-half-plane zero (RPAE) and
$N=0$ for a lower-half-plane zero (RPAE-SU).
Consequently, the time-domain kernels of both models have
the retarded form of \Eref{eq:h}, with the energy origin shifted
by the channel threshold if necessary. 

For a minimum-phase amplitude (with no upper-half-plane zeros or other
inner factors) and suitable asymptotic normalization, the phase is
related to the logarithm of its modulus by the Hilbert transform. With
$\mathcal H f(E)=\pi^{-1}\mathrm{PV}\int f(E')/(E-E')\dd E'$, the
minimum-phase relation is $\arg D=\mathcal H\ln|D|$ up to a constant,
subject to convergence or appropriate subtractions. Additional
all-pass factors are not determined by the modulus. In particular, the
logarithmic Hilbert transform (LHT) of a cross section requires removal of known kinematic factors and
a consistent phase reference \cite{Ji2024}.

At fixed cross-section parameters, the two choices $g=\pm|g|$
give amplitudes $D_0$ ($g>0$) and $D_1$ ($g<0$) with identical moduli,
for the same constant $C$. Their ratio
is the Blaschke factor
\be
 B(\omega)=\frac{D_1}{D_0}
 =\frac{\omega-E_z-\ii a}{\omega-E_z+\ii a},
 \qquad a=\gamma_p|g|,\quad |B|=1.
\ee
Its contribution to the time delay is
\be\label{eq:blaschke}
 \tau_1-\tau_0=\frac{2a}{(\omega-E_z)^2+a^2},
 \qquad \int_{-\infty}^{\infty}(\tau_1-\tau_0)\dd\omega=2\pi.
\ee
The integral extends over the entire real axis of the model, not
just the physical atomic continuum. This is the winding correction
of \cite{Ji2024}. The distinction between causality and phase
uniqueness was established in the general dispersion theory 
\cite{Toll1956} (Sec.~4). Under the conditions of that theory, the
canonical (minimum-phase) solution has the smallest phase derivative
among causal solutions with the same modulus. Each upper-half-plane
zero introduces an additional Blaschke phase with a non-negative
phase derivative and a total phase variation of $2\pi$. Causality
alone determines neither the location nor the number of these zeros.

Unlike this fixed-modulus construction, the
microscopic SU corrections in \Fref{fig:ArKr} modify both the
modulus and the phase. The success of the independent Fano fits
supports the interpretation of the delay reversal as a change in
the half-plane of the local complex zero, but does not establish
the global winding number of the exact atomic amplitude. Both
local branches are retarded, demonstrating explicitly that either
sign of the photoionization time delay is compatible with causality.

\subsection{Tracing the zero in the complex energy plane}

To trace the change of the local winding number as the SU interaction
is introduced, we scale the correction in Eq.~(\ref{eq:rpae-su}) as
\be\label{eq:su-scale}
\Delta V_{\rm SU}\longrightarrow\lambda\Delta V_{\rm SU},
\qquad 0\leq\lambda\leq 1.
\ee
The RPAE equations are solved independently for each value of $\lambda$,
with all other parameters held fixed. Thus $\lambda=0$ corresponds to
RPAE and $\lambda=1$ to the full correction retained in the present
RPAE-SU model. Unlike the cross-section fits of Sec.~3.3, here we fit
the complex photoionization amplitudes directly to
Eq.~(\ref{eq:localD}) over 38--48 eV for Ar and 35--48 eV for Kr.

\begin{figure}[htbp]
\ig{0.45\linewidth}{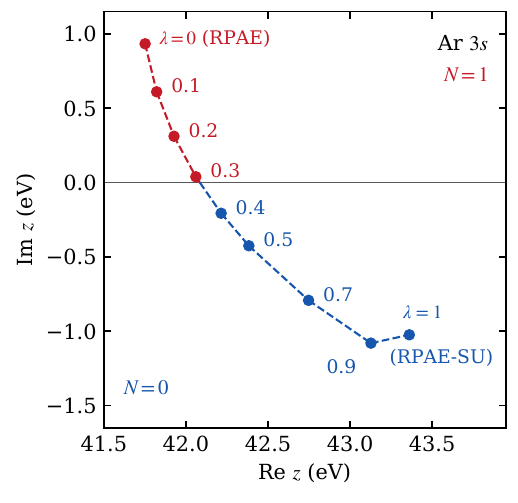}
%{Fig0/Ar/Ar3s_zero_trajectory_color_v3.pdf}
\ig{0.45\linewidth}{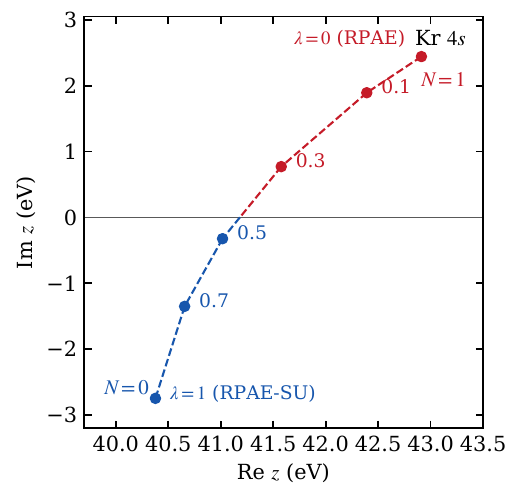}
%{Fig0/Kr/Kr4s_zero_trajectory_color_v3.pdf}
\caption{\small Trajectories of the complex zeros $z$ of the Ar $3s$
  (left) and Kr $4s$ (right) photoionization amplitudes as the SU
  correction to the interchannel interaction is scaled by $\lambda$ in
  Eq.~(\ref{eq:su-scale}).  The numbers next to the symbols indicate
  the values of $\lambda$.  In both panels, red and blue denote the
  upper and lower half-planes, respectively.  The dashed lines guide
  the eye.}
\label{fig:zero-trajectory}
\end{figure}

Figure~\ref{fig:zero-trajectory} shows that the SU corrections induce
the same change in the local winding number from $N=1$ to $N=0$ in
both atoms.  The interpolated crossings occur at
$\lambda_c\simeq 0.32$ for Ar and 0.44 for Kr. The poles remain in the
lower half-plane, preserving the retarded character of the response.
The scan thus connects the two phase branches of Sec.~3.3 through
continuous variation of a microscopic interaction.

\section{Alkaline-earth $ns$ minima: opposite relativistic branches}\label{sec:alkaline}

The third CM mechanism is illustrated by the valence-shell
photoionization of Mg, Ca and Sr \cite{Singor2025}. Unlike the
correlation-induced ACMs of Sec.~3, these minima originate in the
radial cancellation of the valence $ns\to Ep$ dipole matrix element.
In the relativistic random phase approximation (RRPA)
\cite{PhysRevA.20.964,1402-4896-21-3-4-029}, the two channels
$ns_{1/2}\to Ep_{1/2}$ and $ns_{1/2}\to Ep_{3/2}$ have separate
minima. The RRPA calculations \cite{Singor2025} include seven
relativistic channels originating from the valence $ns$ and subvalence
$(n-1)p$ shells. The coupling to the latter shell is relatively weak
near the valence ionization threshold.

\begin{figure}[htbp]
\centering
\ig{\linewidth}{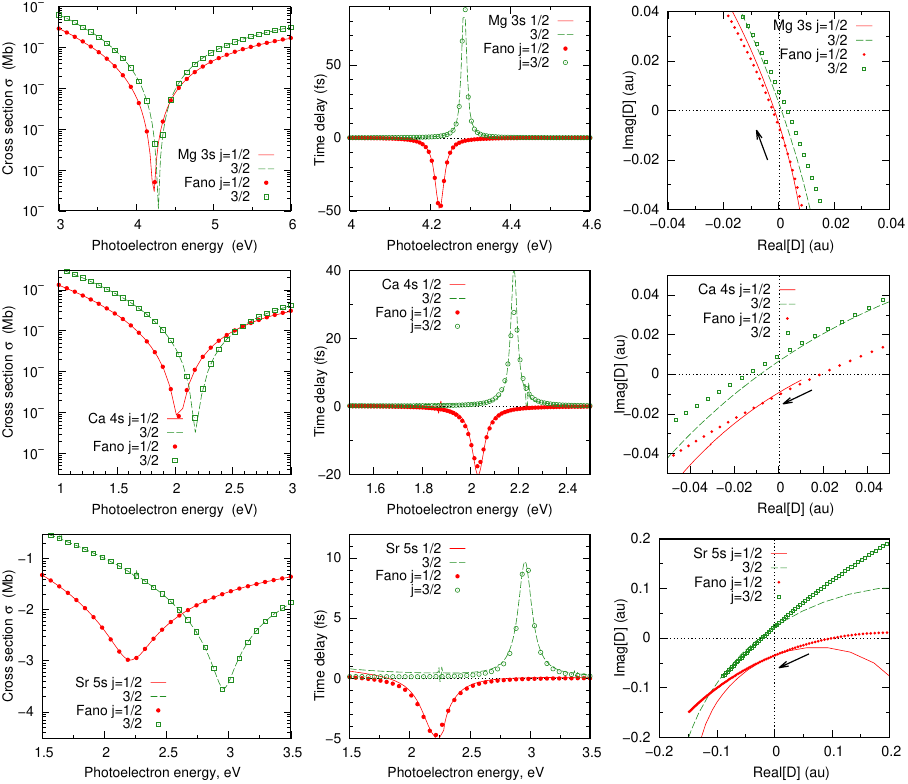}%{Fig7/Fig7.pdf}

% \hs{-5mm}
% \ig{0.35\linewidth}{Fig7/MGa.eps}
% \hs{-7mm}
% \ig{0.35\linewidth}{Fig7/MGb.eps}
% \hs{-7mm}
% \ig{0.35\linewidth}{Fig7/MGc.eps}

% \hs{-5mm}
% \ig{0.35\linewidth}{Fig7/CAa.eps}
% \hs{-7mm}
% \ig{0.35\linewidth}{Fig7/CAb.eps}
% \hs{-7mm}
% \ig{0.35\linewidth}{Fig7/CAc.eps}

% \hs{-5mm}
% \ig{0.35\linewidth}{Fig7/SRa.eps}
% \hs{-7mm}
% \ig{0.35\linewidth}{Fig7/SRb.eps}
% \hs{-7mm}
% \ig{0.35\linewidth}{Fig7/SRc.eps}

\caption{\small Partial photoionization cross sections (left column),
  Wigner time delays (middle column), and trajectories of the complex
  dipole amplitudes (right column) for the Mg $3s$ (top row), Ca $4s$
  (middle row), and Sr $5s$ (bottom row) subshells. The relativistic
  $ns_{1/2}\to Ep_{1/2}$ and $ns_{1/2}\to Ep_{3/2}$ channels are shown
  in red and green, respectively. The numerical RRPA results are
  compared with the Fano parameterization of the cross sections
  [Eq.~(\ref{eq:fano-cross})] as well as the corresponding
  reconstructions of the Wigner time delays
  [Eq.~(\ref{eq:fano-delay})] and complex dipole amplitudes
  [Eq.~(\ref{eq:pair})].  The Fano reconstructions employ $g>0$ for
  the $j=1/2$ channel and $g<0$ for the $j=3/2$ channel, consistent
  with the winding behavior of the corresponding RRPA complex
  amplitudes around the origin. Curves denote numerical RRPA results
  and symbols denote Fano reconstructions.  The arrows in the right
  column indicate the direction of increasing photoelectron energy.  }

\label{fig:alkaline-fano}
\end{figure}

Figure~\ref{fig:alkaline-fano} extends the analysis of
Fig.~\ref{fig:ArKr} to the two relativistic channels, with the
photoelectron energy measured from the ionization threshold. The
separation of the partial cross-section minima increases along the
sequence from Mg to Sr. The Fano fits in the left column reproduce the
partial cross sections closely.  The middle column demonstrates that
the Fano reconstruction using Eq.~(\ref{eq:fano-delay}) reproduces the
opposite signs and qualitative shapes of the RRPA time delays near the
respective minima. The right column compares the numerical RRPA
complex amplitudes with their Fano reconstructions using
Eq.~(\ref{eq:pair}). The agreement is particularly good near the
minima, although deviations become apparent away from them, especially
for the heavier atoms. 

In the notation of Eqs.~(\ref{eq:pair}) and (\ref{eq:fano-zp}),
the $j=1/2$ channel corresponds to $g>0$ and the $j=3/2$ channel
to $g<0$. The former local model has its zero in the lower half-plane
and the latter in the upper half-plane. Their local winding numbers
are zero and one, respectively, while both poles remain in the lower
half-plane. Equation~(\ref{eq:fano-delay}) thus accounts for the
opposite signs of the rapid phase excursions near the respective
minima. As in Sec.~3.3, the cross sections alone cannot select the
sign of $g$; the numerical complex amplitudes supply this information.
The opposite local windings are compatible with retardedness and do
not establish the global winding numbers of the exact RRPA amplitudes.
The signs are the robust result of the numerical phase comparison;
the magnitudes of the reconstructed extrema are sensitive to the
depth and sampling of the minima, particularly for small $|g|$.

The relativistic splitting of the Cooper minimum thus provides
another realization of the winding-number ambiguity discussed
in Sec.~3.3. Unlike the correlation-induced reversal of the time
delay in noble gases, the two opposite phase branches coexist
in the relativistic photoionization channels of the same atom.
As the separation of the partial cross-section minima increases
from Mg to Sr, the associated positive and negative time-delay
excursions become increasingly separated in energy. The RRPA
results identify the opposite local phase branches but do not
isolate a unique microscopic interaction responsible for the
positions of the zeros. Both branches are compatible with a
retarded response, irrespective of the sign and magnitude of
their phase derivatives.

\subsection{Relativistic scaling of the complex zeros}

The gradual phase variation and oppositely signed time delays in the
two SO-split photoionization channels are relativistic  effects. In the
nonrelativistic single-channel picture, the CM arises from a geometric
node of the radial dipole integral and is accompanied by an abrupt
phase jump of $\pi$ \cite{Singor2025}.

\begin{figure}[htbp]
\ig{1.05\linewidth}{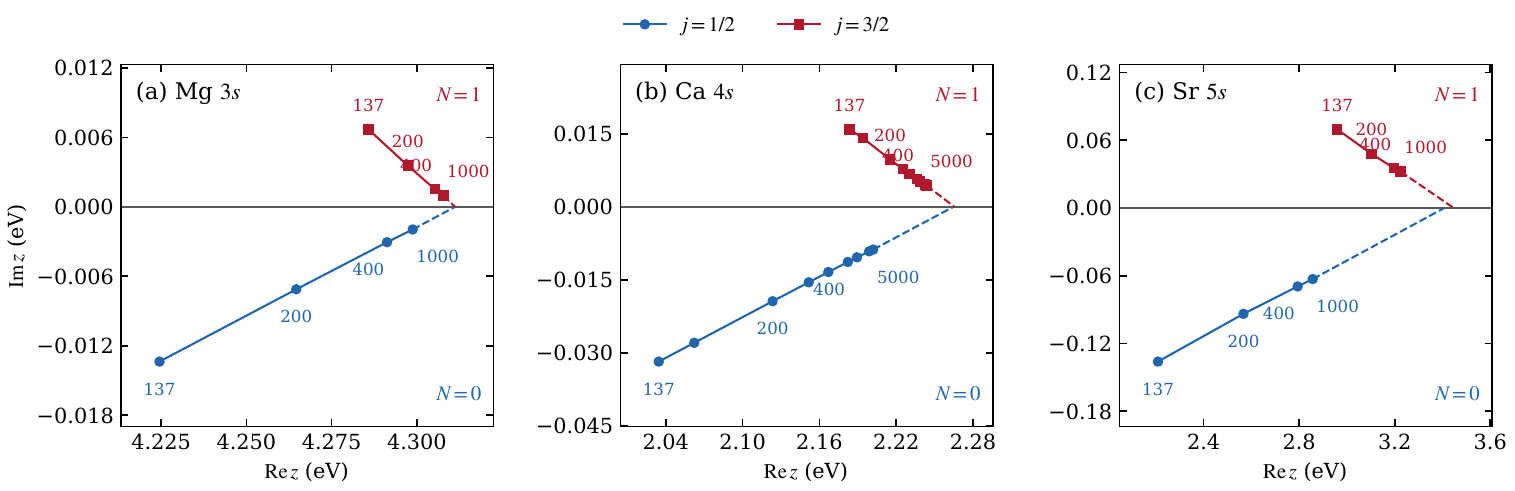}
%{Fig7/Mg_Ca_Sr_zero_trajectories.pdf}
\caption{\small Trajectories of the complex zeros $z$ of the Mg $3s$
  (a), Ca $4s$ (b), and Sr $5s$ (c) photoionization amplitudes as the
  speed of light $c$ is varied in the RRPA calculation with fixed
  Dirac--Fock orbitals.  Blue circles and red squares denote the
  $j=1/2$ and $j=3/2$ channels, respectively. The numbers next to
  selected symbols indicate $c$ in atomic units. The solid lines
  connect the calculated points, and the dashed lines show linear
  extrapolations to the real energy axis. The photoelectron energies
  are measured relative to the fixed ionization threshold of each
  atom. The local winding numbers $N=0$ and $N=1$ correspond to the
  lower and upper half-planes, respectively.}
\label{fig:alkaline-zero-trace}
\end{figure}

To examine the sensitivity of the complex zeros to relativistic
effects in the multichannel response, we vary the speed of light $c$
in the RRPA calculation while keeping the underlying Dirac--Fock
orbitals and their binding energies fixed throughout each scan shown
in Fig.~\ref{fig:alkaline-zero-trace}. Thus the ionization threshold
$I_p$ remains unchanged, and the complex zero positions are expressed
relative to this threshold. The zeros are extracted directly from
local cubic polynomial fits to the complex RRPA dipole amplitudes near
the respective minima.

Figure~\ref{fig:alkaline-zero-trace} reveals a systematic pattern
across the three alkaline-earth atoms. As $c$ increases, the two zeros
approach the real energy axis from opposite half-planes along nearly
straight trajectories.  Geometric extrapolations of these trajectories
intersect the real energy axis at nearly the same energy for the two
relativistic channels in each atom, but do not represent the limit
$c\to\infty$.  According to Eq.~(\ref{eq:winding-count}), the zero
counts remain unchanged and the local winding numbers retain their
respective values $N=0$ and $N=1$ for $j=1/2$ and $j=3/2$.

A particularly striking feature is the approximate ratio
\be
 \frac{\operatorname{Im}z_{1/2}}{\operatorname{Im}z_{3/2}}
 \simeq -2
 =\frac{\langle\bm{l}\cdot\bm{s}\rangle_{1/2}}
 {\langle\bm{l}\cdot\bm{s}\rangle_{3/2}},
 \label{eq:so-zero-ratio}
 \ee where the spin--orbit eigenvalues for the outgoing $p$ electron
 are $-1$ and $+1/2$, respectively. This ratio is reproduced to within
 approximately 3\% throughout the scans for all three atoms by the
 direct complex-amplitude fits. For the four common values of $c$
 (137, 200, 400 and 1000 au), the ratios range from $-2.001$ to $-1.956$.

A first-order perturbative interpretation can be given in a phase
 convention in which the unperturbed amplitude is locally real and has
 a simple zero at $E_0$. Writing $D_j=D_0+\delta D_j$, the displacement
 of the zero is, to first order,
\be
 z_j-E_0\simeq-\frac{\delta D_j(E_0)}{D'_0(E_0)}.
 \label{eq:zero-perturbation}
\ee
If the leading imaginary correction is spin--orbit induced and
 proportional to $\langle\bm{l}\cdot\bm{s}\rangle_j$, the common
 unperturbed slope immediately gives Eq.~(\ref{eq:so-zero-ratio}).
 The eigenvalues fix the ratio and opposition of the imaginary
 displacements, whereas their overall sign depends on the coupling
 coefficient and the unperturbed amplitude slope.
 The ratio also equals minus the inverse ratio of the multiplet
 degeneracies, reflecting the vanishing trace of the spin--orbit
 operator over the $p$ multiplet. Thus the leading imaginary
 displacements satisfy
\be
 2\operatorname{Im}z_{1/2}+4\operatorname{Im}z_{3/2}\simeq 0.
\ee
Higher-order relativistic corrections can break this cancellation,
 particularly at smaller $c$. The numerical scans are consistent
 with this first-order interpretation but do not independently isolate the
 perturbative orders.

The opposite signs of the spin--orbit eigenvalues thus provide a
 natural interpretation of the placement of the two complex zeros in
 opposite half-planes and of their local winding numbers, $N=0$ for
 $j=1/2$ and $N=1$ for $j=3/2$. This correspondence concerns the
 imaginary parts of the zeros, not their full complex displacements.
 Indeed, the real parts of both zeros increase with $c$, rather than
 moving in opposite directions. A common scalar-relativistic contribution
 to the real displacement is allowed in Eq.~(\ref{eq:zero-perturbation}),
 in addition to the spin-dependent contribution. The observed real-part
 trajectories are consistent with such a contribution, although the
 present scans do not separate it quantitatively from other corrections.

 \section{Discussion: microscopic origins of negative photoionization
   delays}\label{sec:discussion}

 The three classes of CM exhibit distinct physical mechanisms but
 share a common local analytical description. In Ar $3p$, directional
 advancement is dominated by the variation of the signed relative
 dipole amplitude rather than by an unusually negative elastic
 scattering delay. The angle-integrated convexity bound
 (\ref{eq:weight}) follows from positive channel weights, whereas the
 lower limit (\ref{eq:zerobound}) follows from the particular
 zero--pole fit. Neither is a universal causality bound on the
 photoionization phase derivative.  For Ar $3s$ and Kr $4s$, selected
 virtual SU excitations in the interchannel interaction suffice to
 reverse the primary-channel delay. This provides a microscopic link
 to the correlations responsible for the sign reversal of the Fano
 asymmetry parameter in Ar autoionization. The Ar result reproduces
 qualitatively the sign reversal of the time delay identified by
 \citet{LiMingxuan2025}; the Kr result extends it to another atom and
 motivates an attosecond measurement. The restricted SU treatment does
 not establish that additional dipole-vertex corrections are
 negligible. In particular, the overestimate of the Kr cross section
 above the ACM in Fig.~\ref{fig:ArKr} limits the quantitative accuracy
 that can be attributed to the predicted delay. Further theoretical studies and
experimental measurements are therefore warranted.

The generalized Fano parameterization provides a link between the
microscopic calculations and the analytical causality argument.  In
Fig.~\ref{fig:ArKr}, the SU corrections change both the modulus and
the phase of the amplitude. The independent cross-section fits, with
the phase branches selected from the microscopic amplitudes, reproduce
the delay reversal and identify a change in the half-plane of the
local complex zero. Figure~\ref{fig:zero-trajectory} traces this
transition as the SU correction is gradually introduced in both
atoms. In Fig.~\ref{fig:alkaline-fano}, opposite branches coexist in
the two relativistic channels of Mg, Ca and Sr.  Their reconstructed
delays illustrate how the separation and depth of the partial minima
affect the phase derivatives. The systematic zero trajectories in
Fig.~\ref{fig:alkaline-zero-trace} and the spin--orbit eigenvalue
ratio in Eq.~(\ref{eq:so-zero-ratio}) provide a physical
interpretation of the opposite local winding numbers. The SU and
relativistic scans are complementary controlled variations of the
correlated response at fixed atomic structure.

At fixed modulus the two local phase branches differ by the Blaschke
factor of Sec.~3.3, whose phase derivative is given by
Eq.~(\ref{eq:blaschke}). Retardedness permits both branches. While the
general dispersion theory of \citet{Toll1956} allows this phase
ambiguity, the present calculations connect the realization of the
local phase branches to microscopic atomic interactions. The SU scans
in Sec.~3.4 trace a change in the local winding number, whereas the
relativistic scans in Sec.~4.1 trace the approach of the two zeros
toward the real axis from opposite half-planes without a crossing over
the calculated range. Neither behavior requires a violation of
retardedness.  A common feature of all three mechanisms is that the
negative delay excursions are associated with the minimum-phase branch
of the local zero--pole representation. At fixed modulus, the
alternative branch with an upper-half-plane zero acquires an
additional positive Blaschke contribution to the time delay. The
positive excursions associated with upper-half-plane zeros thus
involve additional phase structure beyond the local minimum-phase
solution.

\section{Conclusion}\label{sec:conclusion}

Negative photoionization delays at atomic Cooper minima have distinct
microscopic origins. In Ar $3p$, the nearly $-100$~as
polarization-axis delay is predominantly an interference effect
arising from the rapid variation of the signed $d/s$ amplitude
ratio. The angle-integrated delay obeys an exact positive-weight
channel bound, while the local retarded zero--pole fit
gives a separate, model-dependent lower limit of
approximately $-109$~as.

For Ar $3s$ and Kr $4s$, virtual SU corrections restricted to the
interchannel Coulomb kernel reverse the positive RPAE delays near the
ACM. This reproduces the sign reversal identified by
\citet{LiMingxuan2025} in Ar and predicts a negative delay in Kr,
subject to the cross-section discrepancy and limitations of the
restricted nonrelativistic model. The generalized Fano fits reproduce
the calculated cross sections and the signs of the delay excursions
once the phase branch is specified.  The reversal corresponds to a
change in the half-plane of the local complex zero. Progressive
scaling of the SU correction traces this transition in both atoms. In
Mg, Ca and Sr, the same parameterization accounts for opposite delay
signs in the relativistic $Ep_{1/2}$ and $Ep_{3/2}$ channels, with the
extrema separating as the SO splitting of the minima
increases.  The systematic tracing of the complex zeros in Mg, Ca and
Sr reveals that the ratio of their imaginary parts closely follows the
spin--orbit eigenvalue ratio of $-2$. This correspondence is
consistent with a spin--orbit interpretation of the opposite local
winding numbers and phase excursions.

The three physical mechanisms examined here admit a common
analytical interpretation in terms of the complex zeros of
the photoionization amplitude. Partial-wave interference,
many-electron correlations and relativistic SO splitting
provide distinct physical realizations of this analytical
structure. In all three cases, the imposed lower-half-plane
pole ensures retardedness of the local rational response,
irrespective of the position of its zero. The zero half-plane
fixes the sign of its contribution to the delay, not necessarily
that of the total delay. Neither the cross section nor causality
alone selects the phase branch. In all three mechanisms examined here,
the negative delay excursions are associated with the local
minimum-phase branch. The local winding numbers
characterize the fitted models rather than the global atomic
amplitudes. Negative photoionization time delays are therefore
a manifestation of the microscopic dynamics of photoionization
rather than a violation of causality.

\section*{Acknowledgments}

The author acknowledges support from the Australian
Research Council under Discovery Project DP230101253.
Computational resources were provided by the National
Computational Infrastructure (NCI), Australia.

\section*{Data availability statement}
The Ar and Kr results are based on numerical RPAE and RPAE-SU
calculations. The alkaline-earth results at the physical speed of
light are based on the original numerical RRPA calculations
\cite{Singor2025}.  The zero trajectories in
Fig.~\ref{fig:alkaline-zero-trace} additionally use new RRPA
calculations with varied speed of light and fixed Dirac--Fock
orbitals.  The comparison curves of Li et al. were digitized from
their published results.

The numerical data supporting the findings of this study are available
from the author upon reasonable request.

%%%%%%%%%%

\bibliographystyle{iopart-num-citet}
\small
%\bibliography{references,mypapers}

\providecommand{\newblock}{}

\end{document}